\documentclass[aps,twocolumn,showpacs]{revtex4}
\usepackage{graphicx}
\usepackage{color}
\usepackage{times}
\usepackage{graphicx}
\usepackage{pstricks,pst-grad}

\begin{document}
\title{Collective excitations in noninteracting and degenerate 1-3D electron gas under isotropic scattering}
\author{M.V. Cheremisin and \fbox{A.P. Dmitriev}}
\affiliation{A.F.Ioffe Physical-Technical Institute, 194021, St.Petersburg, Russia}

\date{\today}
\begin{abstract}
In absence of the external fields, self consistent solution of the Boltzmann equation for noninteracting and degenerate electron
gas of arbitrary dimensionality is investigated. Assuming that the scattering of carriers is isotropic, a collective excitations
spectra for arbitrary frequency, wavelength and momentum relaxation time are found. As the frequency increases, a sequential
transition from Maxwell-type relaxation mode to collective excitations and, finally, the quasi particle mode occurs.
\end{abstract}
\maketitle

The Boltzmann equation\cite{Lifshitz1981} remains the most widely used tool for studying transport phenomena in solid state physics,
including the modern field of low-dimensional systems. In the presence of externally applied electric and magnetic fields,
density and temperature gradients, and arbitrary particle scattering, solving the Boltzmann equation and even its
linearized version in the form of the Bloch equation presents an challenge task. In this paper we will show an example
of a problem in which the solution of the Boltzmann equation can be significantly simplified.

We intend to study the collective excitation(plasmon) of strongly degenerated electron gas of arbitrary dimensionality.
Further, unless otherwise specified, we will consider the electron spectrum to be quadratic and isotropic. In the absence of
external fields, collective excitation is a local disturbance of the electron density, the amplitude and shape
of which self-consistently depend on the electric (magnetic) fields it creates. The evolution of excitation is described by
non-stationary Boltzmann equation:
\begin{equation}
\frac{\partial f}{\partial t}+\mathbf{v} \nabla f-e\mathbf{E}\frac{\partial f}{\partial \mathbf{p}} =-\frac{f-f_{0}}{\tau}.
\label{Boltzmann_base}\\
\end{equation}
Here, we assume that the momentum relaxation time $\tau$ corresponds to the presence of only isotropic scatterers.
Then, $f(\mathbf{r},t,\mathbf{v})$ denotes the probability density function defined in coordinate-momentum space. Averaging the
distribution function $f$ over all directions of the momentum yields the function $f_{0}(\mathbf{r},t,v)=\frac{1}{4\pi}\int f(\mathbf{r},t,\mathbf{v})d\Omega_{v}$, which enters into the Eq.(\ref{Boltzmann_base}). Integrating the Boltzmann
Eq.(\ref{Boltzmann_base}) over the zero $\mathbf{p}^{0}$ and first $\mathbf{p}^{1}$ moment yields, respectively, the usual
continuity and momentum conservation equations.

Let us represent the distribution function as a superposition of the Fermi equilibrium function $f_{F}(\varepsilon)$ and its small
deviation $g(\mathbf{r},t,\mathbf{v})$:
\begin{equation}
f(\mathbf{r},t,\mathbf{v})=f_{F}(\varepsilon)+g(\mathbf{r},t,\mathbf{v}),
\label{Nenequilibrium_probability}\\
\end{equation}
The Boltzmann Eq.(\ref{Boltzmann_base}) linearized with respect to small deviation $g$ takes the form
\begin{equation}
\frac{\partial g}{\partial t}+\mathbf{v}\nabla g +\frac{g}{\tau}=e\mathbf{E v}\frac{\partial f_{F}}{\partial \varepsilon}+\frac{g_{0}}{\tau},
\label{Boltzmann_linearized_1}\\
\end{equation}
Here, $\frac{\partial f_{F}}{\partial \varepsilon}=-\delta(\varepsilon-\varepsilon_{F})$ is the derivative of the Fermi function with respect
to energy at $T \rightarrow 0$. Then, we define the equilibrium distribution function $g_{0}(\mathbf{r},t,v)=\frac{1}{4\pi}\int g(\mathbf{r},t,\mathbf{v})d\Omega_{v}$ is given by averaging of the nonequilibrium component over the solid angle in the momentum space.

\section{3D electron gas}
\label{3D electron gas}
Hereafter, our goal is to find a solution to the linearized Boltzmann Eq.(\ref{Boltzmann_linearized_1}) and investigate the
collective modes for strongly degenerated 3D electron gas. Since only electrons with Fermi energy are relevant, the relaxation time
in the Boltzmann Eq.(\ref{Boltzmann_linearized_1}) can be set as a constant. Taking into account the above, the non-equilibrium
distribution function can be represented as $g(\mathbf{r},t,\mathbf{v})=\tilde{g}(\mathbf{r},t,\mathbf{v}_{F})\delta(\varepsilon-\varepsilon_{F})$
and, then similar $g_{0}(\mathbf{r},t,v)=\tilde{g}_{0}(\mathbf{r},t,v_{F})\delta(\varepsilon-\varepsilon_{F})$ for equilibrium part. Note that
the quantity $\tilde{g}$ we introduced is proportional to the normal displacement\cite{Pines1966} of the Fermi surface at a point with a given
momentum. With the help of these notations, Eq.(\ref{Boltzmann_linearized_1}) yields
\begin{equation}
\frac{\partial \tilde{g}}{\partial t}+\mathbf{v}_{F}\nabla \tilde{g} +\frac{\tilde{g}}{\tau}=e\mathbf{E} \mathbf{v}_{F}+\frac{\tilde{g}_{0}}{\tau},
\label{Boltzmann_linearized_20}\\
\end{equation}
where $v_{F}$ is the Fermi velocity. To proceed, we define the nonequilibrium carrier density
\begin{equation}
\rho(\mathbf{r},t)=\int \tilde{g}(\mathbf{r},t,\mathbf{v}_{F})\eta_{3} \frac{d\Omega_{v_{F}}}{4\pi},
\label{Nonequilibtium_density}\\
\end{equation}
where $\eta_{3}=\int \delta(\varepsilon-\varepsilon_{F})\frac{2d^{3}\mathbf{p}}{(2\pi\hbar)^{3}}=\frac{m^{2}v_{F}}{\pi^{2}\hbar^{3}}$ is the density
of 3D states at the Fermi level. Let us note that the volume of the three-dimensional sphere of momenta $V_{3d}=4\pi p^{3}/3$ uniquely determines
the  isoenergetic sphere area in the form $S_{3d}=\frac{dV_{3d}}{dp}=4\pi p^{2}$. Accordingly, in Eq.(\ref{Nonequilibtium_density}), the
integration is performed over the solid angles of isoenergetic Fermi sphere in the momentum space. Using the function $\tilde{g}$ introduced
above we rewrite Eq.(\ref{Boltzmann_linearized_20}) as follows:
\begin{equation}
\frac{\partial \tilde{g}}{\partial t}+\mathbf{v}_{F}\nabla \tilde{g} +\frac{\tilde{g}}{\tau}=-\frac{e^{2}\eta_{3}}{\epsilon}
\int \frac{\mathbf{v}_{F}\nabla \tilde{g}(\mathbf{r-r'},t,\mathbf{v}_{F})}{r'} \frac{d\Omega_{v_{F}}}{4\pi}d^{3}\mathbf{r'} +
\label{Boltzmann_linearized_21}\\
\end{equation}
\[+\frac{1}{\tau} \tilde{g_{0}}(\mathbf{r},t,v_{F}). \]
Here, we used an explicit expression for the electric field
$\mathbf{E}(\mathbf{r},t)=\frac{e}{\epsilon}\nabla \int \frac{\rho(\mathbf {r'},t)}{|\mathbf{r}-\mathbf{r'}|}d^{3}
\mathbf{r'}=\frac{e}{\epsilon} \int \frac{\nabla\rho(\mathbf {r}-\mathbf {r'},t)}{r'}d^{3}\mathbf{r'}$ given by Poisson law.

Seeking a solution to Eq.(\ref{Boltzmann_linearized_21}) in the form of a Fourier integral
$\tilde{g}(\mathbf{r},t,\mathbf{v}_{F})=\int \tilde{g}_{k\omega}e^{i\mathbf{kr}-i\omega t} \frac{d^{3}\mathbf{k}}{(2\pi)^{3}}\frac{d\omega}{(2\pi)}$
we obtain the following equation
\begin{equation}
\left (-i\omega+i\mathbf{v}_{F}\mathbf{k}+\frac{1}{\tau}\right )\tilde{g}_{k\omega}=
\frac{\tilde{g}_{0k\omega}}{\tau}-i\mathbf{v}_{F}\mathbf{k}\cdot U_{k}\eta_{3} \tilde{g}_{0k\omega},
\label{Boltzmann_linearized_22}\\
\end{equation}
where $U_{k}=4\pi e^{2}/\epsilon k^{2}$ is the Fourier transform of the Coulomb energy.
Eq.(\ref{Boltzmann_linearized_22}) can be rewritten in a more suitable form as
\begin{equation}
\tilde{g}_{k\omega}= \frac{\tilde{g}_{0k\omega}}{i\tau (\mathbf{v}_{F}\mathbf{k} -\omega -i/\tau)}-
U_{k}\eta_{3}\frac{\mathbf{v}_{F}\mathbf{k}\cdot \tilde{g}_{0k\omega}}{(\mathbf{v}_{F}\mathbf{k} -\omega -i/\tau)}.
\label{Boltzmann_linearized_23}\\
\end{equation}
By directing the polar axis along the wave vector $\mathbf{k}$ one can easily average Eq.(\ref{Boltzmann_linearized_23}) over the directions of
the Fermi velocity $\mathbf{v}_{F}$ and, then reduce both of its parts by a common factor $\tilde{g}_{0k\omega}$.
Finally, we obtain the equation
\begin{equation}
I_{d}=-\frac{(1+\lambda_{d})\tau}{i+(\omega\tau+i)\lambda_{d}},
\label{Boltzmann_linearized_24}\\
\end{equation}
valid for present 3D case and, moreover, the reduced dimensions $d=1,2$. The integral $I_{3}=\frac{1}{4\pi}\int \limits_{0}^{2\pi}d\varphi \int \limits_{0}^{\pi} \frac{\sin{\theta}d\theta}{v_{F}k\cos{\theta} -\omega -i/\tau}$ defines the interaction between the collective mode and electrons at the Fermi surface. Then, we introduce the key parameter of the problem $\lambda_{3}=U_{k}\eta_{3}=k_{TF}^{2}/k^{2}$, where $k_{TF}=\sqrt{3}\omega_{p}/v_{F}$ is the Thomas-Fermi inverse screening length, $\omega_{p}=\sqrt{\frac{4\pi n_{0}e^{2}}{m \epsilon}}$ is the 3D plasmon frequency\cite{Tonks1933}. Then, $n_{0}=\frac{k^{3}_{F}}{3\pi^{2}}$ denotes the equilibrium density of 3D electrons, $k_{F}$ is the Fermi vector. In addition, we further use another representation, namely
$\lambda_{3}=3\left (\frac{\omega_{p}\tau}{kl} \right )^{2}$,  where $l=v_{F}\tau$ is the carriers mean free path.

Evaluating the above integral and performing tedious algebraic manipulations we find out the transcendental equation
\begin{equation}
\ln{\frac{1-i(\omega\tau+kl)}{1-i(\omega\tau-kl)}} = \frac{2kl}{i+\omega\tau \zeta},
\label{Boltzmann_transcendental_1}\\
\end{equation}
where $\zeta=\frac{\lambda_{3}}{1+\lambda_{3}}<1$ is the auxiliary parameter. The Eq.(\ref{Boltzmann_transcendental_1})
represents an implicit form of the dispersion law for \emph{arbitrary} carrier relaxation time, frequency and wave vector of
plasma excitations. Despite the apparent complexity of Eq.(\ref{Boltzmann_transcendental_1}), in a number of important cases
its solution can be found analytically. Remarkably, Eq.(\ref{Boltzmann_transcendental_1})
is analogous to that deduced in Ref.\cite{Lifshitz1980} for a non-dissipative electron gas, i.e. when $\tau \rightarrow \infty$.

Let's first consider the low frequency range $\omega\tau \ll 1$ which is equivalent to the smallness of the carriers mean free path compared to the wavelength. Actually, the local thermodynamic equilibrium is established on the length scales less than the plasma excitation wavelength. Expansion of Eq.(\ref{Boltzmann_transcendental_1}) gives the relaxation branches
\begin{equation}
\omega_{-}=-i/\tau, \qquad \omega_{+}=-i\tau(\omega_{p}^{2} + v_{F}^{2}k^{2}/3).
\label{Maxwell_relaxation_spreading}\\
\end{equation}
Evidently, the relaxation process as a whole will be determined only by the slowest component $\omega_{+}$, which readily gives the conventional Maxwell\cite{Maxwell1867} time $\tau_{m} =1/\omega_{p}^{2}\tau=\frac{\epsilon}{4\pi\sigma}$. Note the downward correction of Maxwell time due
diffusion term in Eq.(\ref{Maxwell_relaxation_spreading}). As expected, for the low-frequency hydrodynamic limit under consideration the prefactor
of the diffusion term represents\cite{Pines1966} the sound wave velocity $s=v_{F}/\sqrt{3}$ in 3D dimension case.

For high frequencies $\omega\tau \geq 1$ the scattering of charge carriers does not lead to the establishment of thermodynamic equilibrium. Instead of hydrodynamic mode one would consider the fast collective excitations associated with Fermi surface distortion\cite{Lifshitz1980}. The initially equilibrium Fermi sphere takes the form of a surface of revolution, elongated in the direction of wave propagation and flattened in the opposite direction.
Within the high frequency limit Eq.(\ref{Boltzmann_transcendental_1}) gives the dispersion law
\begin{equation}
\omega=-\frac{i}{2\tau} \pm \sqrt{\omega_{p}^{2}+\frac{3}{5}v_{F}^{2}k^{2}},
\label{Low_damped_Plasmon}\\
\end{equation}
which generalize the result obtained in Refs.\cite{Jackson1962,Levitov2003} for dissipationless electron gas.

Finally, for even higher frequencies $\omega\tau \gg 1$ Eq.(\ref{Boltzmann_transcendental_1}) reconstructs the quasi-particle excitations $\omega=\pm v_{F}k$ discussed in literature\cite{Levitov2003}.

\section{2D electron gas}
\label{2D electron gas}
Let us employ the proposed method to calculate the plasmon spectrum of 2D carriers. One needs to find a solution
to the linearized Boltzmann Eq.(\ref{Boltzmann_linearized_1}) for non-equilibrium distribution function $g(\mathbf{r},t,\mathbf{v})$,
where $\mathbf{r}$ and $\mathbf{v}$ are now the in the plane radius vector and velocity of a electron. It should be noted that the total
number ("volume") of states in a two-dimensional momentum space is equal to $V_{2d}=\pi p^{2}$, which, in turn, uniquely determines
the isoenergetic region(circle) according to the general expression $S_{2d}=\frac{dV_{2d}}{dp}=2\pi p$.
Averaging the non-equilibrium distribution function over the polar angle on a two-dimensional momentum surface yields the equilibrium component
$g_{0}(\mathbf{r},t,v)=\frac{1}{2\pi}\int g(\mathbf{r},t,\mathbf{v})d\varphi$. Similar to the three-dimensional case, we will consider electrons with energies close to the Fermi energy. Therefore, we set $g(\mathbf{r},t,\mathbf{v})=\tilde{g}(\mathbf{r},t,\mathbf{v}_{F})\delta(\varepsilon-\varepsilon_{F})$.

It is easy to generalize the linearized Boltzmann Eq.(\ref{Boltzmann_linearized_20}) to the current 2D case by substituting
the in-plane electric field $\mathbf{E}(\mathbf{r},t)=e\int \frac{\nabla \rho_{s}(\mathbf{r}-\mathbf{r'},t)}{r'}d^{2}\mathbf{r'}$. Here,
$\rho_{s}(\mathbf{r},t)=\int g\frac{2d^{2}\mathbf{p}}{(2\pi\hbar)^{2}}=\eta_{2}\tilde{g}_{0}$
is density of the spatial inhomogeneity, $\eta_{2}=\frac{m}{\pi\hbar^{2}}$ is the density of 2D states at the Fermi level.

Let us find a solution to Eq.(\ref{Boltzmann_linearized_20}) in the form of a Fourier integral
$\tilde{g}(\mathbf{r},t,\mathbf{v}_{F})=\int \tilde{g}_{q\omega}e^{i\mathbf{qr}-i\omega t} \frac{d^{2}\mathbf{q}}{(2\pi)^{2}}\frac{d\omega}{(2\pi)}$.
Taking into account the Fourier transform of the 2D Coulomb energy $U_{q}=2\pi e^{2}/\epsilon q$, we obtain
\begin{equation}
\left (-i\omega+i\mathbf{v}_{F}\mathbf{q}+\frac{1}{\tau}\right )\tilde{g}_{q\omega}=\frac{1}{\tau}\tilde{g}_{0q\omega} -
i\mathbf{v}_{F}\mathbf{q} \cdot U_{q}\eta_{2} \tilde{g}_{0q\omega}.
\label{2D_Boltzmann_linearized_1}\\
\end{equation}
The Eq.(\ref{2D_Boltzmann_linearized_1}) is similar to that specified by Eq.(\ref{Boltzmann_linearized_22}) for 3D case.
So we are again faced with the task of solving the transcendental Eq.(\ref{Boltzmann_linearized_24}) for actual 2D case. Consequently, we introduce
the dimensionless parameter $\lambda_{2}=U_{q}\eta_{2}=\frac{q_{TF}}{q}$, where $q_{TF}=2/a_{B}$ is the Thomas-Fermi inverse screening length, $a_{B}=\frac{\epsilon \hbar^{2}}{e^{2}m}$ is the Bohr radius. Then, we define the integral $I_{2}=\frac{1}{2\pi}\int \limits_{0}^{2\pi} \frac{d\varphi}{v_{F}q\cos{\varphi} -\omega -i/\tau}$ over an polar angle in 2D momentum plane. As a result of simple calculations, we obtain the
dispersion law:
\begin{equation}
\omega=\frac{1}{\tau}\cdot \frac{1+\lambda_{2}}{1+2\lambda_{2}}\left(i \pm \sqrt{(1+2\lambda_{2})q^{2}l^{2}-1}\right ).
\label{2D_transcedental}\\
\end{equation}
We emphasize that the size scale of the inhomogeneity $\sim 1/q$ is always greater than the screening length, therefore $\lambda_{2} \gg 1$.
Let us first consider the case $\lambda_{2} (ql)^{2}\ll 1$ corresponding to the condition $1/q \gg l^{2}/a_{B}$
for highly dissipative 2D electron gas and(or) extended inhomogeneity. Actually, this condition corresponds to hydrodynamic mode discussed
above for 3D case. Under this assumption the Eq.(\ref{2D_transcedental}) provides the relaxation spectrum
\begin{equation}
\omega_{-}=-i/\tau, \qquad \omega_{+}=-i(v_{s}q+v_{F}^{2}q^{2}\tau/2),
\label{2D_spreading_law}\\
\end{equation}
where $v_{s}=2\pi \sigma_{s}/\epsilon$ is the velocity dimension parameter first introduced in Ref.\cite{Dyakonov1987}.
Then, $\sigma_{s}=e^{2}n_{s}\tau/m$ is the static conductivity, $n_{s}=\frac{k_{F}^{2}}{2\pi}$ is the equilibrium density of 2D electrons.
Similar to 3D case the relaxation process as a whole would depend on the slowest component $\omega_{+}$ given by Eq.(\ref{2D_spreading_law}).
The leading term in $\omega_{+}$ defines the slow spreading of a charge inhomogeneity first discussed in Ref.\cite{Dyakonov1987}.
As expected, for actual low-frequency hydrodynamic limit the diffusion term contains the prefactor related to 2D sound wave velocity
$s=v_{F}/\sqrt{2}$.

The opposite case $\lambda_{2} (ql)^{2}\gg 1$ of short-range inhomogeneity and(or) high carrier mobility,
the Eq.(\ref{2D_transcedental}) provides the dispersion law for collective mode
\begin{equation}
\omega=-\frac{i}{2\tau} \pm \sqrt{\frac{2\pi e^{2}n_{s}}{\epsilon m}q+\frac{3}{4}v_{F}^{2}q^{2}-\frac{1}{4\tau^{2}}},
\label{2D_Dispersion_isotropic_scattering1}\\
\end{equation}
which generalizes the results obtained in Refs.\cite{Ando1982,Stern1967,Fetter1976} for dissipationless electrons. For ultra short wavelength
limit $\lambda_{2} \ll 1$ Eq.(\ref{2D_transcedental}) gives he dispersion law $\omega=-i/\tau \pm v_{F}q$ expected for quasi-particle excitations\cite{Levitov2003}.

We emphasize that retardation effects are known\cite{Falko1989} to play a significant role for a two-dimensional electron gas of high density and/or mobility.
With this respect one may generalize Eq.(\ref{2D_transcedental}) by substitution $\lambda_{2}\rightarrow q_{s}/\kappa$, where $\kappa=(q^{2}-\frac{\epsilon \mu}{c^{2}}\omega^{2})^{1/2}$ is the extinction coefficient.

In conclusion, we would like to highlight the case of single-layer graphene having a linear spectrum of the form $\varepsilon=\upsilon p$,
where $\upsilon\simeq 10^{8}\text{cm/s}$. It can readily be shown that the dispersion of retarded plasma excitations is still described
by Eq.(\ref{2D_Dispersion_isotropic_scattering1}) upon substitution $\lambda_{2}=q_{sg}/\kappa$, where $q_{sg}=\frac{2e^{2}k_{F}}{\epsilon \hbar \upsilon}$ is inverse Thomas-Fermi screening length for graphene.

\section{1D electron gas}
\label{1D electron gas}
Consider a one-dimensional(1D) electron gas with a length along the x-axis much larger than the cross-sectional width $w$. We will search a solution to
the linearized Boltzmann Eq.(\ref{Boltzmann_linearized_1}) for a nonequilibrium
distribution function $g(x,t,\mathbf{v})$, defined in one-dimensional coordinate-momentum space. It is noteworthy that the total "volume" in the momentum space
in the one-dimensional case is $V_{1d}=2p$. Therefore, the isoenergetic "surface" becomes a constant $S_{1d}=\frac{dV_{1d}}{dp}=2$, associated with two selected
points with momenta $\pm p$. The equilibrium part of the distribution function yields $g_{0}(x,t,v)=\frac{1}{2}\sum \limits_{\mathbf{v}=\pm v} g(x,t,\mathbf{v})$.
As before, we will assume that the energy of the injected particles is close to the Fermi energy, hence
set $g(x,t,\mathbf{v})=\tilde{g}(x,t,\mathbf{v}_{F})\delta(\varepsilon-\varepsilon_{F})$. Taking into account the introduced notations and
representing the desired function in the form of a Fourier
integral $\tilde{g}(x,t,\mathbf{v}_{F})=\int \tilde{g}_{q\omega}e^{iq_{x}x-i\omega t} \frac{dq}{2\pi}\frac{d\omega}{2\pi}$, one can find the solution
to the modified Boltzmann Eq.(\ref{Boltzmann_linearized_20}). Skipping the intermediate calculations similar to those performed above
for the 2D/3D cases, we obtain the relationship
\begin{equation}
\left (-i\omega+i\mathbf{v}_{F}q_{x}+\frac{1}{\tau}\right )\tilde{g}_{q\omega}=\frac{1}{\tau}\tilde{g}_{0q\omega} -
i\mathbf{v}_{F}q_{x}\cdot U_{q_{x}}\eta_{1} \tilde{g}_{0q\omega},
\label{1D_Boltzmann_linearized_1}\\
\end{equation}
which is similar to Eqs.(\ref{Boltzmann_linearized_22},\ref{2D_Boltzmann_linearized_1}). Here,
$U_{q_{x}}=\frac{e^{2}}{\epsilon}\ln{\frac{1}{q_{x}^{2}w^{2}}}$ is the Fourier transform of the
Coulomb energy\cite{Altshuler1985}, valid for wavelengths grater than the 1D wire cross-sectional width, i.e. when $q_{x}^{-1}\geq w$.
Then, $\eta_{1}=\int \delta(\varepsilon-\varepsilon_{F})\frac{2d\mathbf{p}}{2\pi\hbar}=\frac{2}{\pi\hbar v_{F}}$ is the density
of 1D states at Fermi level.

As in the previous 2D/3D cases, Eq.(\ref{1D_Boltzmann_linearized_1}) leads to the transcendental Eq.(\ref{Boltzmann_linearized_24}) with the appropriate substitution of the dimensionless parameter $\lambda_{1}=U_{q_{x}}\eta_{1}=\frac{2e^{2}}{\epsilon \pi \hbar v_{F}}\ln{\frac{1}{q_{x}^{2}w^{2}}}$.
Let us emphasize the peculiarity of the integral
$I_{1}=\frac{1}{2}\sum \limits_{\mathbf{v}=\pm v_{F}} \frac{1}{\mathbf{v}q_{x} -\omega -i/\tau}$ which must be placed
in Eq.(\ref{Boltzmann_linearized_24}). Remarkably, the summation is performed over two single points $\pm v_{F}$
of the isoenergetic "surface" with the weight one half. The solution of the Eq.(\ref{Boltzmann_linearized_24}) gives the following
dispersion law for 1D plasmon excitations
\begin{equation}
\omega_{\pm}=-\frac{i}{2\tau} \pm \sqrt{(1+\lambda_{1})v_{F}^{2}q_{x}^{2}-\frac{1}{4\tau^{2}}}.
\label{1D_Dispersion}\\
\end{equation}
In the long wavelength limit $q_{x}l\ll 1$ one obtains fast(-) and slow(+) relaxation branches of the spectrum
\begin{equation}
\omega_{-}=-i/\tau, \qquad \omega_{+}=-i(1+\lambda_{1}) v_{F}^{2}q_{x}^{2}\tau.
\label{1D_Diffusion}\\
\end{equation}
It is obvious that the relaxation process as a whole depends on the slowest component $\omega_{+}$ of the diffusion type. Let us consider
a long wavelength perturbation and(or) narrow cross-section of 1D wire, i.e. when $q_{x}w \ll 1$. In this case we obtain $\lambda_{1}\gg 1$ and,
hence $\omega_{+}=-iDq_{x}^{2}$, where $D=\frac{\sigma_{l}}{\epsilon}\ln{\frac{1}{q_{x}^{2}w^{2}}}$ is the diffusion coefficient,  $\sigma_{l}=\frac{e^{2}n_{l}\tau}{m}$ is the conductivity, $n_{l}=\frac{2 k_{F}}{\pi}$ is the equilibrium density of carries.
This result coincides with that obtained in Ref.\cite{Dyakonov1987} within the framework of quasi-classical reasoning.

As the wavelength decreases, i.e. when $q_{x}l \gg 1$, the Coulomb interaction $U_{q}\sim \ln(\frac{1}{q_{x}w})$ becomes suppressed.
Omitting the specific details of the spectrum in this case, we present only the final result of quasiparticle excitations
$\omega=-i/\tau \pm v_{F}q_{x}$, when electrostatics $q_{x}w \geq 1$ becomes inapplicable.

\section{Conclusions}
\label{Conclusions}
The self consistent approach to solve Boltzmann equation for strongly degenerate dissipative electron gas of arbitrary dimensionality
is suggested. The spectrum of collective excitations caused by Fermi surface vibration is found for arbitrary frequency, wavelength
and strength of isotropic scattering. Under frequency growth we demonstrate the sequent transition from Maxwell-type relaxation mode
to collective excitations and, finally quasi particle mode.

\bibliography{ISOTROPIC}

\begin{thebibliography}{20}%
\makeatletter
\providecommand \@ifxundefined [1]{%
 \@ifx{#1\undefined}
}%
\providecommand \@ifnum [1]{%
 \ifnum #1\expandafter \@firstoftwo
 \else \expandafter \@secondoftwo
 \fi
}%
\providecommand \@ifx [1]{%
 \ifx #1\expandafter \@firstoftwo
 \else \expandafter \@secondoftwo
 \fi
}%
\providecommand \natexlab [1]{#1}%
\providecommand \enquote  [1]{``#1''}%
\providecommand \bibnamefont  [1]{#1}%
\providecommand \bibfnamefont [1]{#1}%
\providecommand \citenamefont [1]{#1}%
\providecommand \href@noop [0]{\@secondoftwo}%
\providecommand \href [0]{\begingroup \@sanitize@url \@href}%
\providecommand \@href[1]{\@@startlink{#1}\@@href}%
\providecommand \@@href[1]{\endgroup#1\@@endlink}%
\providecommand \@sanitize@url [0]{\catcode `\\12\catcode `\$12\catcode
  `\&12\catcode `\#12\catcode `\^12\catcode `\_12\catcode `\%12\relax}%
\providecommand \@@startlink[1]{}%
\providecommand \@@endlink[0]{}%
\providecommand \url  [0]{\begingroup\@sanitize@url \@url }%
\providecommand \@url [1]{\endgroup\@href {#1}{\urlprefix }}%
\providecommand \urlprefix  [0]{URL }%
\providecommand \Eprint [0]{\href }%
\providecommand \doibase [0]{https://doi.org/}%
\providecommand \selectlanguage [0]{\@gobble}%
\providecommand \bibinfo  [0]{\@secondoftwo}%
\providecommand \bibfield  [0]{\@secondoftwo}%
\providecommand \translation [1]{[#1]}%
\providecommand \BibitemOpen [0]{}%
\providecommand \bibitemStop [0]{}%
\providecommand \bibitemNoStop [0]{.\EOS\space}%
\providecommand \EOS [0]{\spacefactor3000\relax}%
\providecommand \BibitemShut  [1]{\csname bibitem#1\endcsname}%
\let\auto@bib@innerbib\@empty

\bibitem{Lifshitz1981} E.M. Lifshitz and L. P. Pitaevskii, Physical Kinetics, Pergamon Press, (1981).
\bibitem{Pines1966} D.Pines and P. Nozi\`{e}res, The theory of quantum liquids, W.A. Benjamin inc., NY Amsterdam (1966)
\bibitem{Tonks1933} L. Tonks and I. Langmuir, Phys. Rev. {\bf 33}, 195 (1929).
\bibitem{Lifshitz1980} E.M. Lifshitz and L. P. Pitaevskii, Statistical Physics, Part 2: Theory of the Condensed State, Butterworth-Heinemann, (1980).
\bibitem{Maxwell1867} J. C. Maxwell, Electricity and Magnetism, Oxford Clarendon Press (1873).
\bibitem{Jackson1962} J.D. Jackson, Classical Electrodynamicsh, John Wiley and Sons, New York -London, (1962).
\bibitem{Levitov2003} L.S. Levitov, A.V. Shitov, Green's Functions. Problems and Solutions, Fizmatlit, Moscow, (in Russian) (2003).
\bibitem{Dyakonov1987} M. I. D'yakonov and A. S. Furman, Zh. Eksp. Teor. Fiz. {\bf 92}, 1012 (1987) [Soviet Phys. JETP {\bf 65}, 574 (1987)].
\bibitem{Ando1982} T.Ando, A.Fowler and F. Stern, Reviews of Modern Physics {\bf 54}, 437 (1982) 
\bibitem{Stern1967} F. Stern, Phes. Rev. B, {\bf 18}, 546 (1967).
\bibitem{Fetter1976} A.L. Fetter, Ann. Phys., {\bf 81}, 367 (1973).
\bibitem{Falko1989} V.I. Fal'ko and D.E. Khmel'nitskii, Zh. Eksp. Teor. Fiz. {\bf 95}, 1988 (1989) [Sov. Phys. JETP {\bf 68}, 1150 (1989)].
\bibitem{Altshuler1985} L. Altshuler and A. G. Aronov, Electron-Electron Interaction in Disordered Systems, North-Holland, Amsterdam (1985).

\end{thebibliography}%

\end{document}